\pdfoutput=1 
\documentclass[10pt,twocolumn,letterpaper]{article}

\usepackage[letterpaper,hmargin=0.875in,vmargin=1in,columnsep=0.25in]{geometry}
\usepackage[T1]{fontenc}
\usepackage{times}
\usepackage[small]{titlesec}
\usepackage[font=small,labelfont=bf]{caption}
\usepackage{enumitem}
\setlist{topsep=4pt,itemsep=2pt,parsep=2pt}

\usepackage{natbib}
\setcitestyle{authoryear,round,citesep={;},aysep={,},yysep={;}}
\renewcommand{\cite}[1]{\citep{#1}}

\usepackage{amsmath,amssymb,amsfonts}
\usepackage{algorithmic}
\usepackage{graphicx}
\usepackage{multirow}
\usepackage{booktabs}
\usepackage{textcomp}
\usepackage{xcolor}
\usepackage{microtype}
\usepackage{url}
\definecolor{mydarkblue}{rgb}{0,0.08,0.45}
\usepackage[colorlinks=true,linkcolor=mydarkblue,citecolor=mydarkblue,filecolor=mydarkblue,urlcolor=mydarkblue]{hyperref}

\hypersetup{
  pdftitle={Software Techniques to Accelerate Sparse Layers in Very Large Embedding Models},
  pdfauthor={Ji Kim, Anlun Xu, Peitian Pan, Amanda Liu, Pankaj Kanwar, Josh Varty, Arpith Chacko Jacob},
  pdfkeywords={Machine Learning Systems, SparseCore, Large Embedding Models, Compiler Optimizations, Recommendation Systems},
}

\title{\bfseries Software Techniques to Accelerate Sparse Layers in Very Large Embedding Models}
\newcommand{\authoremail}[1]{{\small\href{mailto:#1}{\texttt{#1}}}}
\author{%
  \begin{tabular}{@{}c@{\hspace{1.25em}}c@{\hspace{1.25em}}c@{\hspace{1.25em}}c@{}}
    Ji Kim & Anlun Xu & Peitian Pan & Amanda Liu \\
    \authoremail{jikimjikim@google.com} & \authoremail{anlunx@google.com} &
    \authoremail{peitianpan@google.com} & \authoremail{liuamanda@google.com}
  \end{tabular}\\[2ex]
  \begin{tabular}{@{}c@{\hspace{1.25em}}c@{\hspace{1.25em}}c@{}}
    Pankaj Kanwar & Josh Varty & Arpith Chacko Jacob \\
    \authoremail{pkanwar@google.com} & \authoremail{joshvarty@google.com} &
    \authoremail{arpith@google.com}
  \end{tabular}\\[2ex]
  \normalsize Google%
}
\date{}

\begin{document}

\maketitle

\begin{abstract}
Large Embedding Models (LEMs) are critical for industrial-scale recommendation and personalization systems. These models work on embedding tables that can reach several terabytes in size. While high-level hardware-agnostic scaling techniques such as enhanced sharding, caching, and improving representational capacity are effective to a degree, they fail to address the intrinsic low-level compute, memory, and communication bottlenecks that arise. To accelerate these workloads, domain-specific hardware are used such as the Google TPU which includes a sparsity-focused machine learning core (SparseCore). However, the irregular, dynamic access patterns of production LEMs still frequently overwhelm strict, cost-optimized silicon constraints and necessitate hardware-aware software optimization techniques.
  We provide a production-scale exploration of the emergent bottlenecks of sparse LEM workloads and a pragmatic synthesis of foundational compiler optimizations we implemented, tailored to the architecture of the Google TPU SparseCore. These optimizations include (a) dynamic window pipelining and vector splitting to optimize scratchpad and high bandwidth memory utilization, (b) mod-sharding and novel LEM-aware scheduling to avoid ``hot'' vector clustering on single chips, and (c) tile-shared work queues to avoid tail latencies.
By deploying these techniques across a diverse set of Google-scale production LEM workloads, we demonstrate a 2.3x performance improvement in step time. Our work provides insight into real-world, production-scale sparse workloads and details the SparseCore architecture-aware compiler optimizations we implemented, demonstrating substantial performance improvements.
\end{abstract} 

\section{Introduction}
Sparse workloads are dominated by irregular data movements and memory accesses, making them inherently memory-bound rather than compute-bound \cite{hager2010,roofline,naraparaju2024}. As such, the scalability of Large Embedding Models (LEMs) is limited by the structural conflict between expansive embedding tables and the restricted capacity of high-bandwidth and scratchpad memories \cite{centaur2020}.

\begin{figure}
  \centering
  \includegraphics[width=\columnwidth]{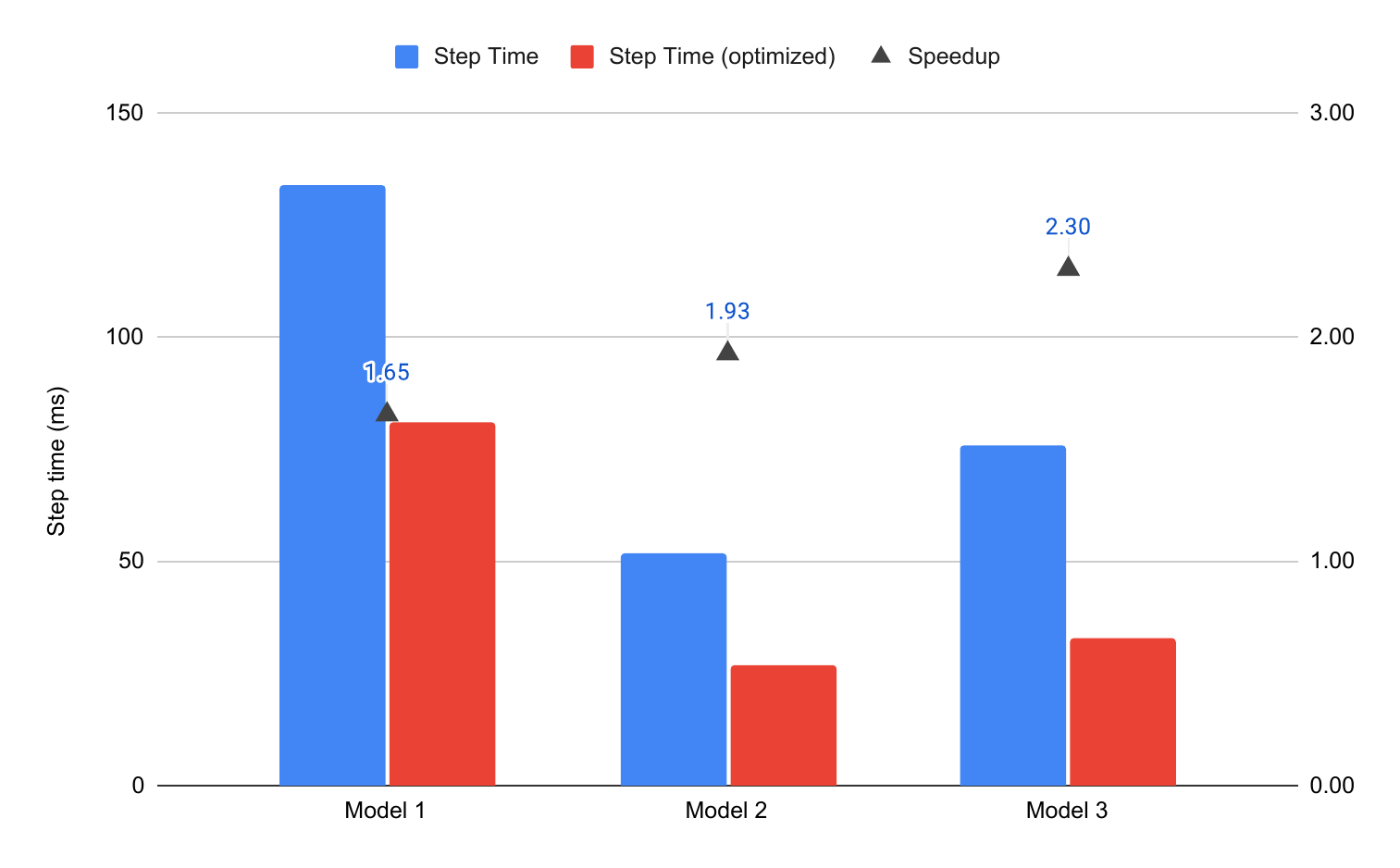}
  \caption{\label{overall_speedup} Improvement in training step time achieved by a subset of optimization techniques (dynamic window pipelining, embedding-aware scheduling) detailed in this paper.}
\end{figure}

Within industrial recommendation workloads, the sparse embedding layers typically surpass the dense compute layers by multiple orders of magnitude in both parameter count and memory footprint \cite{gupta2020}. The immense size of embedding tables, which routinely reach several terabytes, requires partitioning across thousands of accelerators. This in turn creates significant challenges because of non-uniform inter-chip interconnect traffic and severe hotspotting \cite{centaur2020}.

While compute-bound kernels dominate traditional neural networks, LEMs are inherently data-dependent, with performance profiles determined by dynamic input distributions that vary across training iterations \cite{recshard,centaur2020}. Furthermore, standard optimizations targeting dense compute prove inadequate, as the primary workload consists of sparse-dense matrix operations performed on sharded tables containing up to several million entries. Such operations impose severe hardware-level constraints on memory bandwidth and inter-device synchronization that hinder high performance \cite{tpuv42023}.

As feature dimensions and vocabulary scales increase, it is imperative to address the following challenges:
\begin{itemize}
\item Distributed-memory data movement via inter-chip interconnects.
\item Capacity limitations of on-chip scratchpad memories imposed by hardware.
\item Dynamic, sparsity-induced multi-level load imbalance.
\end{itemize}

In this paper, we detail the hardware-aware software techniques used to address the aforementioned challenges specific to LEMs, in order to accelerate model performance across the production fleet. We categorize these optimizations by the specific hardware performance bottlenecks they mitigate. By tailoring high-performance computing (HPC) compiler optimizations directly to the architecture of the TPU SparseCore and sparse LEM workloads, we achieve up to a 2.3$\times$ speedup across real-world production Google models as shown in Figure \ref{overall_speedup}. Although our approach focuses on accelerating LEM performance on the TPU SparseCore, the underlying principles of the techniques are highly generalizable and we expect them to be broadly applicable to other massive, production-scale sparse platforms.

Our work includes the following contributions:
\begin{itemize}
\item A comprehensive analysis of the system- and chip-level performance bottlenecks that manifest when scaling LEMs to trillions of parameters.
\item A suite of hardware-aware optimizations, derived from foundational compiler optimization concepts and specialized to the unique architectural constraints of the SparseCore accelerator and LEM workloads.
\item Industry-scale performance evaluation of the aforementioned optimizations demonstrating their end-to-end impact on production models deployed on datacenter TPUs.
\end{itemize}

\section{Background}

\subsection{Overview of the Sparse Layer of LEMs}
\label{overview}
In LEMs, sparse layers map discrete categorical features to continuous representations. These sparse computations are highly input-dependent, irregular, and memory-bound. During the forward pass of training, feature IDs are used to index into massive embedding tables and then aggregated into dense activation vectors, which are fed into downstream dense layers. In the backward pass, dense layers generate gradients representing the model's loss. These gradients are back-propagated to the sparse layer, updating the relevant rows in the embedding tables.

\begin{figure}
  \centering
  \includegraphics[width=\columnwidth]{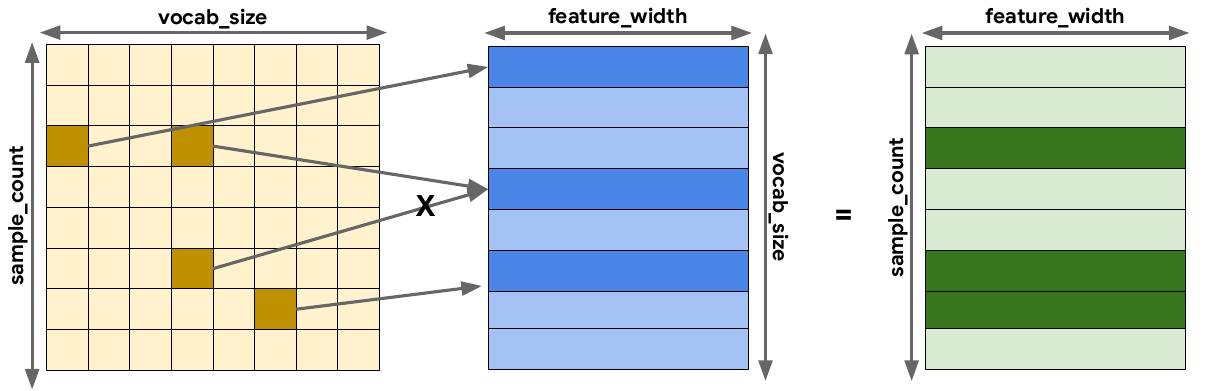}
  \caption{\label{spmm_forward} High-level representation of the forward pass of the sparse layer in LEMs.}
\end{figure}

Both the forward and backward passes can be expressed as sparse-dense matrix multiplication (SpMM). In the forward pass shown in Figure \ref{spmm_forward}, a sparse index matrix ($\mathsf{sample\_count} \times \mathsf{vocab\_size}$) is multiplied by a dense embedding table ($\mathsf{vocab\_size} \times \mathsf{feature\_width}$) to produce a dense activation matrix.

The backward pass mirrors this with a transposed sparse index matrix to accumulate gradients and apply optimizer updates. In the gradient accumulation phase, the transposed sparse index matrix ($\mathsf{vocab\_size} \times \mathsf{sample\_count}$) is multiplied by the dense activation gradient matrix ($\mathsf{sample\_count} \times \mathsf{feature\_width}$) to produce the dense embedding table gradient matrix ($\mathsf{vocab\_size} \times \mathsf{feature\_width}$). This accumulated gradient matrix is subsequently used by the optimizer to apply weight updates to the embedding table in High Bandwidth Memory (HBM).

Production-scale models often exceed the memory capacity of a single chip since these embedding tables routinely scale to several terabytes. Therefore, both the sparse input matrix and the dense embedding tables must be sharded and distributed across multiple chips in the system. The batch of input samples and their associated embedding IDs is sharded along the sample dimension. The embedding table is sharded along the vocabulary dimension, meaning each chip is responsible for serving the feature vectors for a subset of the vocabulary.

However, because the execution of a given workload is highly dependent on input data, the total amount of work and the degree of available parallelism cannot be determined statically. While distributing the execution of SpMM accommodates the physical memory capacity of the hardware, the irregular, data-dependent nature of the computation reduces runtime efficiency. This causes high inter-chip communication overheads, alongside pervasive chip- and core-level load imbalances for on-chip scratchpad memories.

\subsection{TPU SparseCore Architecture}
Modern Google TPU architectures contain the SparseCore alongside the traditional dense TensorCore. The SparseCore is designed specifically for irregular sparse memory-bandwidth-bound operations. A single TPU features a set of SparseCores that can sustain a large number of irregular, sparse memory requests against off-chip HBM. To scale computation across models, TPUs are networked together via the inter-chip interconnect (ICI), a dedicated, high-bandwidth communication topology. Each SparseCore implements a VLIW architecture, composed of a scalar sequencer core that orchestrates parallel execution across multiple compute tiles with wide SIMD units. To sustain the extreme bandwidth demands of sparse lookups, the architecture abandons traditional hardware caches in favor of a deep, software-managed memory hierarchy. This memory hierarchy can be viewed as partitioned into two levels (high-bandwidth and scratchpad memories), each serving a distinct role and capacity within the execution pipeline.

\begin{figure}
  \centering
  \includegraphics[width=\columnwidth]{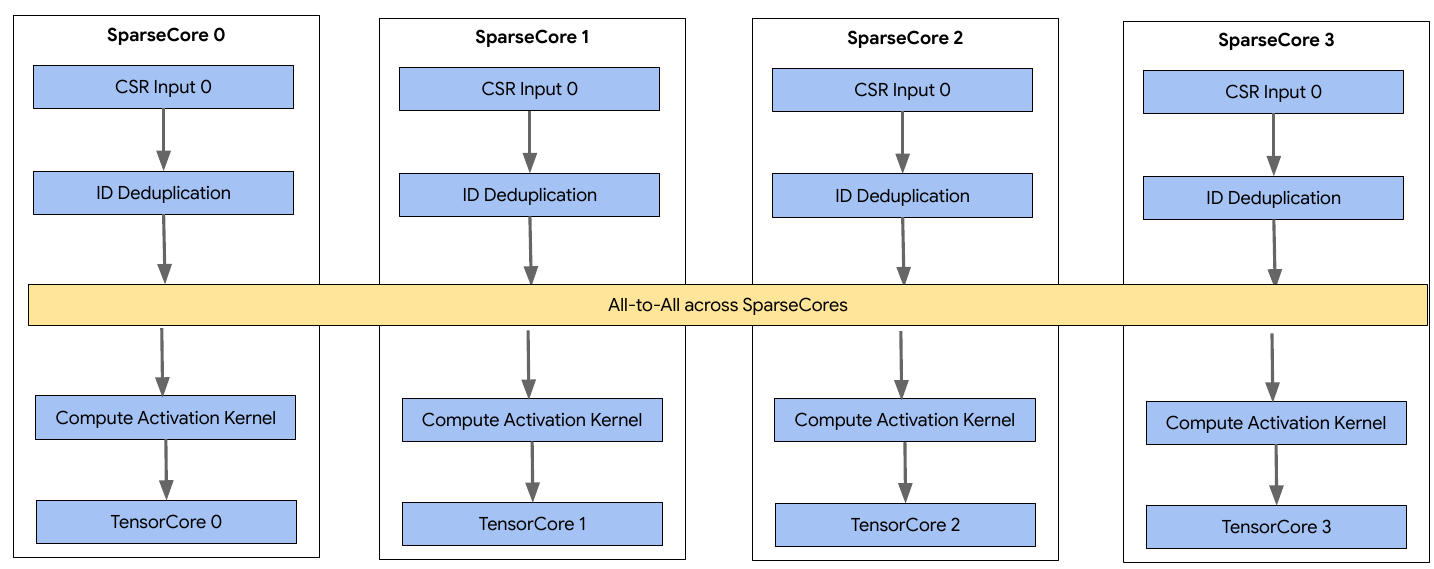}
  \caption{\label{execution_flow} Distributed execution flow of the LEM forward pass on the TPU system.}
\end{figure}

The high-bandwidth memory, or HBM, acts as the main backing store providing the largest storage capacity. It is responsible for housing the massive, vocabulary-sharded embedding tables that must be fetched during execution.

Scratchpad memory, or SPMEM, is the smallest but fastest memory tier, providing ultra-low-latency local SRAM directly to each compute tile. SPMEM is the primary working memory during execution; it stores localized indices, buffers fetched embedding vectors, and holds accumulators for thread-local reduction operations.

Because the SparseCore relies on explicitly managed scratchpads, the per-tile SPMEM capacity limits creates performance bottlenecks. When dynamic workload sparsity causes unpredictable spikes in localized embedding lookups, SPMEM capacity is rapidly exhausted. This architectural hard limit forces expensive memory spills or pipeline stalls, directly causing the severe core-level load imbalances and capacity limitations that bottleneck LEM scaling.

\subsection{LEM Execution Flow on SparseCore}
In Figure \ref{execution_flow}, we show the end-to-end execution flow of the LEM sparse layer across a multi-device TPU cluster with four representative SparseCore devices. As described in Section \ref{overview}, embedding tables in LEMs typically exceed the memory capacity of a single chip, so embedding tables are vocabulary-sharded across the HBM of multiple SparseCores.

Sparse inputs arrive at each SparseCore in Compressed Sparse Row (CSR) format. In real-world workloads, multiple samples within a single batch frequently request the exact same feature ID, representing a commonly-shared attribute. Prior to any inter-chip communication, each SparseCore executes an ID deduplication kernel on its local slice of input indices before broadcasting these requests to the SparseCore network via the ICI. This deduplication drastically compresses the index payload and minimizes traffic over the ICI. We detail the mechanics and traffic reduction opportunities of ID deduplication in Section \ref{deduplication_section}.

Following ID deduplication, the SparseCores perform an all-to-all collective exchange. In this phase, each SparseCore uses deduplicated embedding IDs to gather required embedding vectors from the sharded embedding tables hosted across the TPU topology. We discuss collective communication optimizations and latency hiding in Section \ref{hide_latency_section}.

Once the required parameters arrive at destination devices, each SparseCore executes the activation kernel. This kernel performs the SpMM reduction within the fast, chip-local SPMEM and hands off resulting dense activation vectors directly to the adjacent TensorCore for downstream dense layer processing. We explore the associated core-level memory constraints, scratchpad staging, and specialized compute kernels in detail in Sections \ref{spmem_limit_section} and \ref{dynamic_sparsity_section}.

\section{Hardware-Aware Optimizations for Accelerating LEMs}
LEMs offer a unique set of challenges that must be addressed to achieve peak hardware efficiency. We group these challenges into three categories, presenting targeted compiler and runtime techniques for each.

\subsection{Data-Dependent Data Movement Across Chip Interconnect}
\begin{figure}
  \centering
  \includegraphics[width=\columnwidth]{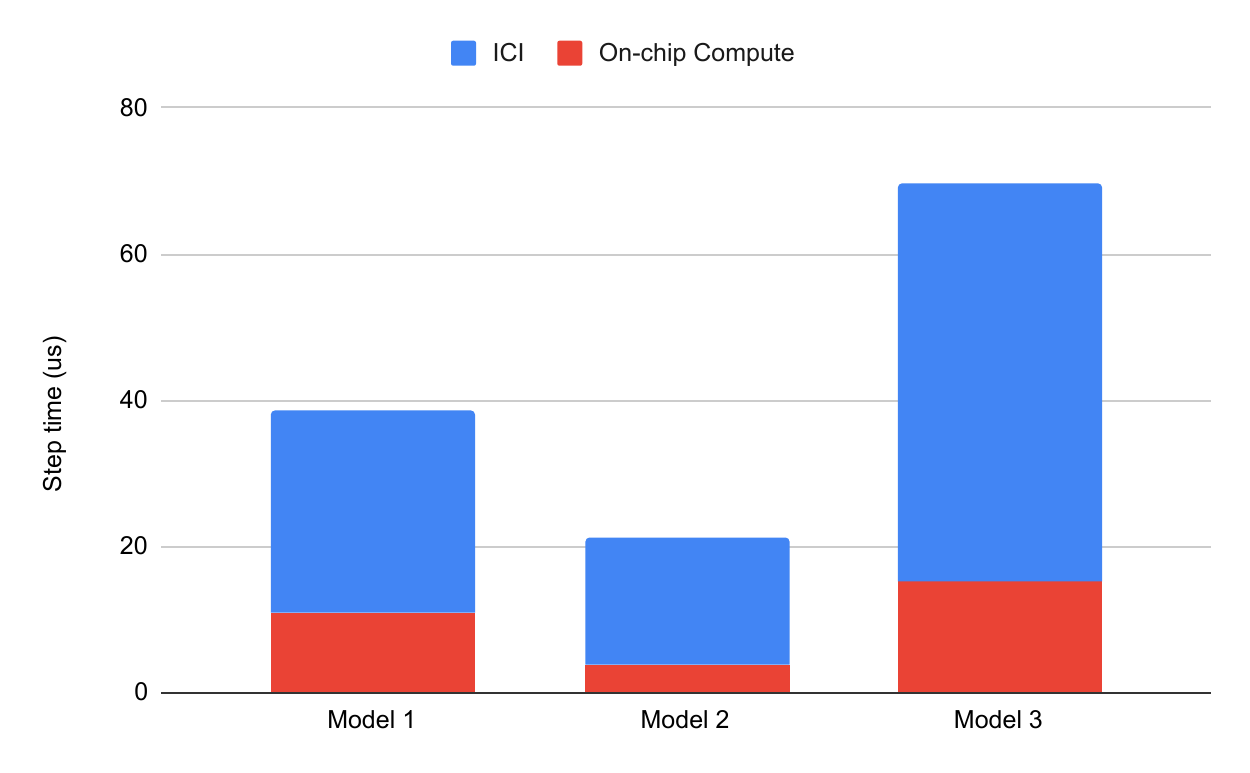}
  \caption{\label{step_time} Step time breakdown between on-chip computation and inter-chip communication.}
\end{figure}

Scaling LEMs necessitates vocabulary-sharding massive parameter tables across many accelerator chips. Consequently, data movement over the Inter-Chip Interconnect (ICI) becomes a primary performance bottleneck. As shown in Figure \ref{step_time}, unoptimized production LEMs spend well over $50\%$ of total training step time on inter-chip communication, leaving compute tiles idling while waiting for remote parameter transfers.

\begin{figure}
  \centering
  \includegraphics[width=\columnwidth]{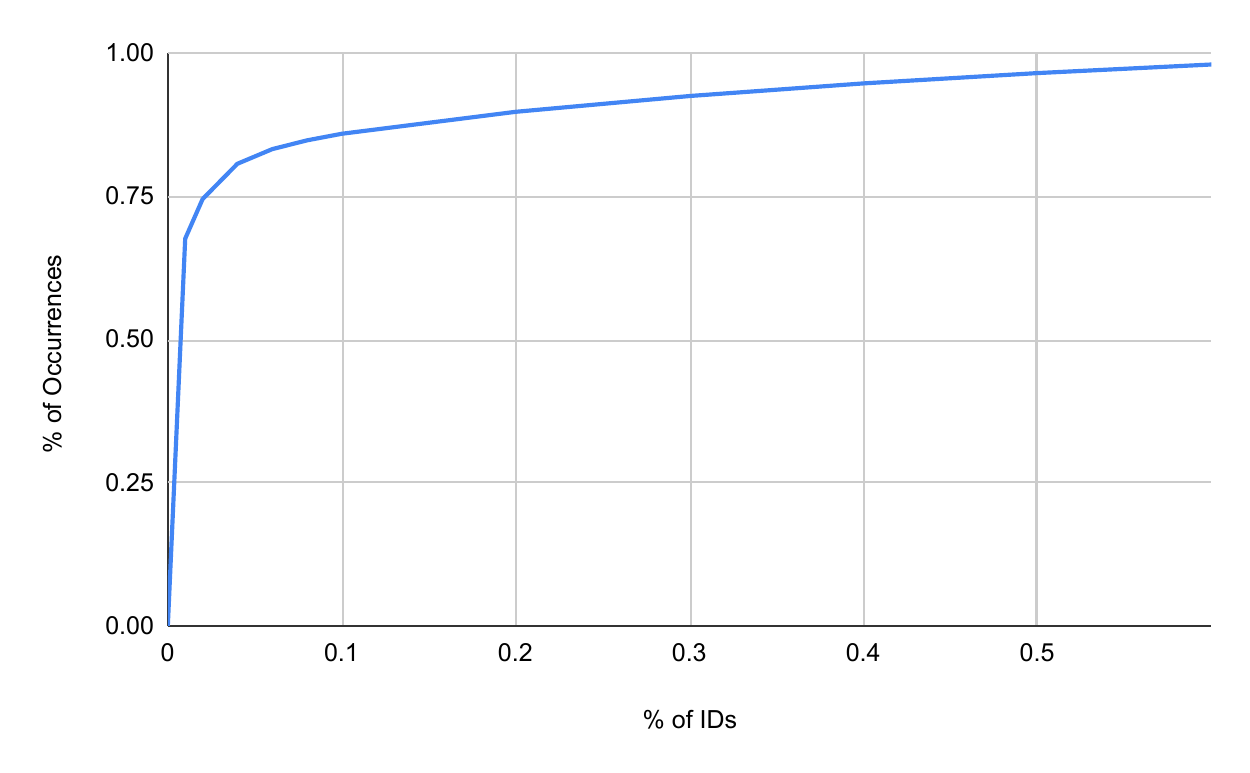}
  \caption{\label{id_time} Percentage of IDs vs.\ percentage of occurrences in production LEMs.}
\end{figure}

To eliminate this communication overhead, we analyze empirical data movement patterns in production workloads. As illustrated in Figure \ref{id_time}, lookup distributions exhibit extreme power-law skew, where just $0.01\%$ of unique embedding IDs accounts for roughly $80\%$ of all lookup occurrences. Millions of samples across a batch repeatedly request the exact same small set of ``hot'' parameters. This extreme redundancy motivates deduplicating redundant gathers (Section \ref{deduplication_section}), where local ID deduplication on each SparseCore collapses duplicate requests prior to network dispatch, eliminating up to $90\%$ of redundant ICI traffic.

Even after local deduplication, the remaining lookup requests must be routed across the network to their corresponding remote shards. If embedding tables are poorly partitioned, shards hosting popular table entries absorb a disproportionate volume of request traffic. This severe load imbalance induces inter-chip network congestion and creates memory bandwidth hotspots on destination chips. Because standard static sharding strategies rely primarily on static properties of the workload network topology, they are fundamentally ill-equipped to handle the highly skewed, input-dependent nature of sparse embedding lookups. To mitigate this dynamic skew, we implement hot-spot avoidant sharding (Section \ref{hot_spot_section}), which systematically identifies frequently accessed IDs and intelligently redistributes them across the cluster to balance collective exchanges.

Finally, to hide remaining network latencies that cannot be eliminated by deduplication or sharding alone, we introduce embedding-aware scheduling in Section \ref{hide_latency_section}. While generic static schedulers lack visibility into sparse execution, our Latency Hiding Scheduler incorporates a specialized cost model parameterized by embedding-table-specific properties such as feature widths, sample counts, and lookup volumes. By accurately estimating latencies of both compute kernels and ICI collective operations, the scheduler statically constructs optimal execution schedules that overlap inter-chip communication with local vector compute.

\subsubsection{Deduplicating Redundant Gathers}
\label{deduplication_section}
\begin{figure}
  \centering
  \includegraphics[width=\columnwidth]{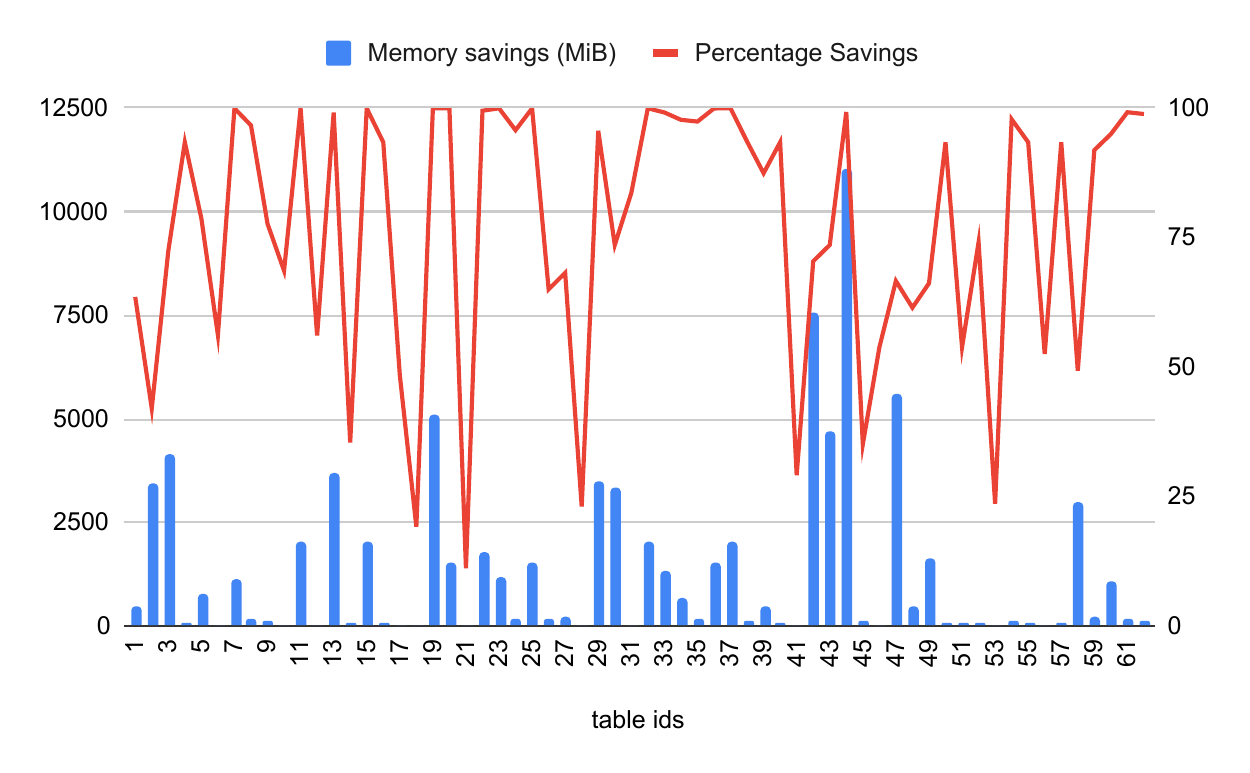}
  \caption{\label{dedup_redundant_gathers} Reductions in inter-chip communication volume from deduplicating redundant gathers.}
\end{figure}

One approach to minimizing data transferred over ICI is ensuring that an embedding vector is only requested once by a given SparseCore. To do this, each chip dynamically deduplicates requests. The effectiveness of this optimization depends on the number of times the same embedding vector is requested across multiple samples.

Our empirical analysis, presented in Figure \ref{dedup_redundant_gathers}, indicates substantial opportunity to reduce ICI traffic by deduplicating redundant gathers across production LEM embedding tables. While deduplication reduces ICI traffic, the tradeoff is additional computational overhead to broadcast gathered unique embedding vectors or gradients to each requesting sample or ID. In the backward pass, reduction is performed hierarchically to further reduce network traffic: once on the local chip, then again across all partially reduced gradients gathered from remote chips.

\subsubsection{Embedding-Aware Scheduling}
\label{hide_latency_section}
\begin{figure}
  \centering
  \includegraphics[width=\columnwidth]{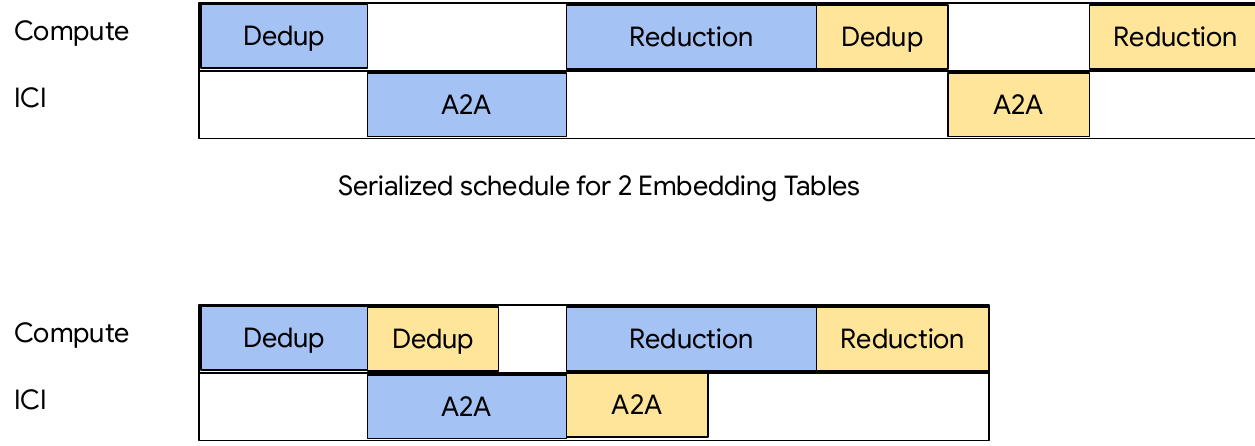}
  \caption{\label{intertable_scheduling} Example of inter-table latency-hiding scheduling.}
\end{figure}

To accelerate LEM workloads, we enhanced the compiler scheduler with domain awareness of sparse communication and computation characteristics. During the forward pass, a chip must gather embedding vectors that reside on remote chips via all-to-all collective operations over ICI. Even when optimizations like deduplication reduce total transfer volume, communication latency creates pipeline bubbles where compute units sit idle waiting for data. Figure \ref{intertable_scheduling} contrasts a naive schedule containing idle compute bubbles with an optimized, reordered schedule that effectively hides communication latency.

\begin{table*}
\centering
\caption{\label{lhs_table} Performance impact of LEM-aware Latency Hiding Scheduling (LHS) across production model profiles.}
\begin{tabular}{lcccccc}
\toprule
& \multicolumn{2}{c}{\textbf{Raw Step Time (ms)}} & \multicolumn{2}{c}{\textbf{Schedule Step Time (ms)}} & \multicolumn{2}{c}{\textbf{Overlap Efficiency}} \\
\cmidrule(lr){2-3} \cmidrule(lr){4-5} \cmidrule(lr){6-7}
\textbf{Production Model Type} & \textbf{Collectives} & \textbf{Compute} & \textbf{Serialized} & \textbf{Latency-Hiding} & \textbf{Bound (ms)} & \textbf{Hidden \%} \\
\midrule
Model A: ICI-Bound & 26.7 & 23.6 & 50.3 & 30.4 & 26.7 & 84.3\% \\
Model B: Compute-Bound & 32.7 & 69.4 & 102.1 & 70.9 & 69.4 & 95.4\% \\
\bottomrule
\end{tabular}
\end{table*}

To perform latency-hiding task reordering, the compiler uses embedding-aware scheduling heuristics based on cost approximations of different operations. Computational cost is approximated by the size of update vectors and activation reductions. Interconnect cost is approximated by the volume of vectors transferred in all-to-all collective operations.

The scheduler reorders independent, compute-intensive tasks to execute concurrently with high-bandwidth, latency-heavy ICI transfers. It explicitly avoids scheduling consecutive ICI-intensive operations, interleaving heavy compute tasks with heavy communication transfers. By launching asynchronous ICI transfers and immediately switching execution to independent compute tasks, communication latency is hidden behind computation.

Table \ref{lhs_table} shows the performance impact of the Latency-Hiding Scheduler across production model profiles representing different bottleneck regimes. For ICI-bound workloads, LHS successfully masks 84.3\% of compute latency behind communication transfers, reducing total step time from 50.3\,ms to 30.4\,ms, within 3.7\,ms of the theoretical lower bound (26.7\,ms). Similarly, for compute-heavy workloads with a 102.1\,ms serialized baseline, the scheduler achieves 95.4\% overlap efficiency, lowering step time to 70.9\,ms against a 69.4\,ms bound. Across both regimes, LHS consistently eliminates pipeline bubbles and recovers up to 95.4\% of hideable latency, demonstrating that compiler-managed task interleaving effectively mitigates network bottlenecks in hyper-scale LEM training.

\subsubsection{Hot-Spot Avoidant Sharding}
\label{hot_spot_section}
A significant challenge in distributed LEM training is load imbalance across chips resulting from power-law lookup distributions (e.g., Zipf's law), where a small fraction of IDs (e.g., popular video IDs, trending products, or common search queries) account for the vast majority of lookups. These embedding IDs are accessed far more frequently than others within a given training batch. Commonly-used vectors frequently cluster together sequentially in the vocabulary dimension. Under standard div-sharding, vectors are divided contiguously into sequential blocks and assigned to chips. This results in shards hosting popular ranges bearing disproportionately high loads, leading to severe communication imbalance and increased step time.

\begin{figure}
  \centering
  \includegraphics[width=\columnwidth]{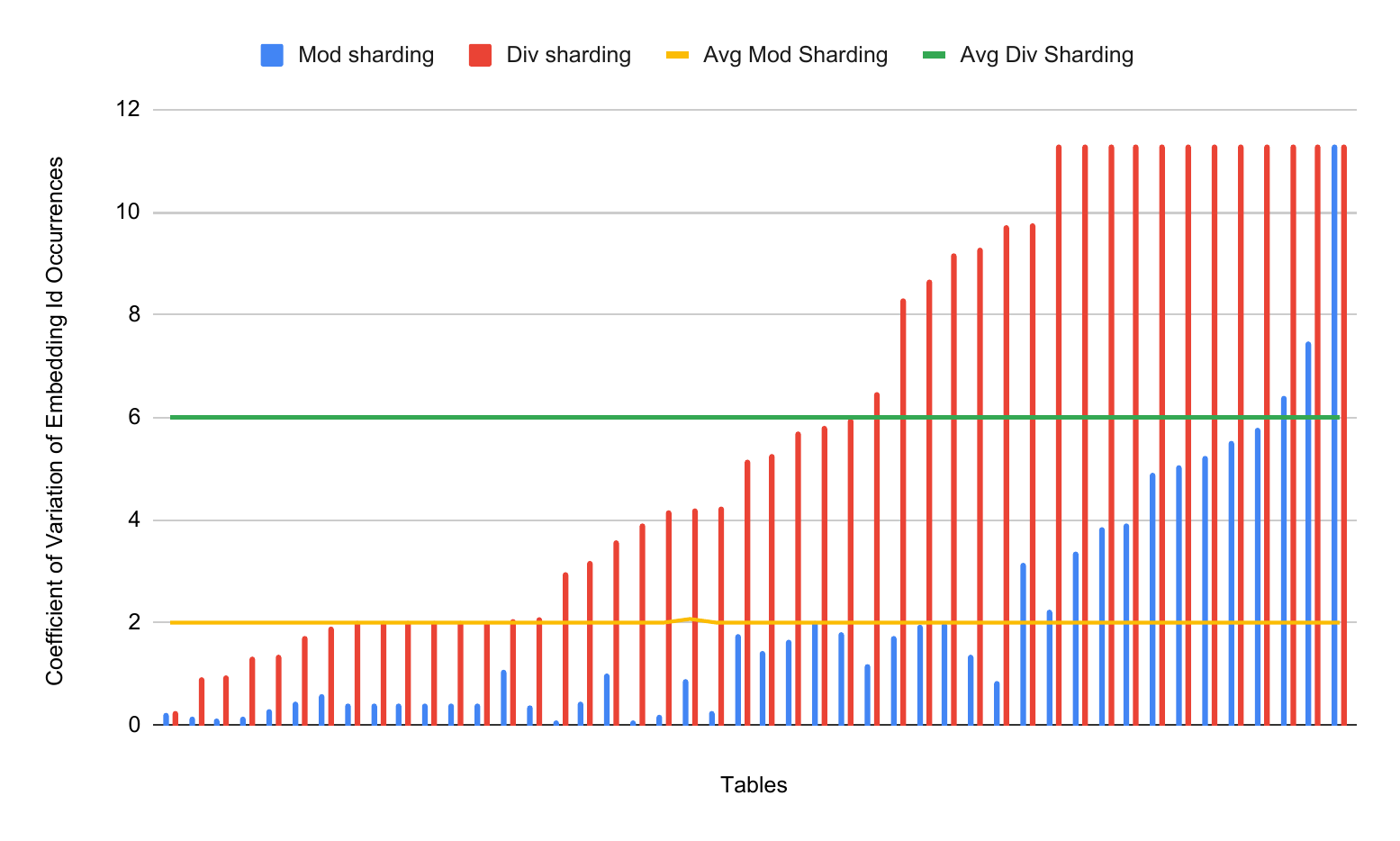}
  \caption{\label{partition_occurrences} Coefficient of variation of embedding ID occurrences across partitions when using mod- and div-sharding.}
\end{figure}

To prevent localized traffic spikes, our compiler implements a mod-sharding strategy. Rather than assigning contiguous blocks, mod-sharding distributes embeddings by applying a modulo operation to the embedding ID based on the number of target chips, yielding a round-robin assignment. Mod-sharding effectively scatters clustered ``hot'' vectors across all available shards, ensuring that lookup and gradient update workloads associated with popular embeddings are evenly distributed across the entire system.

Figure \ref{partition_occurrences} shows how mod-sharding reduces spatial skew (coefficient of variation) compared to div-sharding. Evaluating the standard deviation and mean of lookup traffic across all shards demonstrates that mod-sharding significantly balances traffic distributions across partitions, allowing the distributed cluster to absorb skewed access patterns and avoid single-chip bottlenecks.

\subsection{Addressing Limited Capacity of Fast, Scratchpad Memories}
\label{spmem_limit_section}
The tension between memory capacity and access latency represents a fundamental architectural tradeoff. High-performance accelerators like the TPU SparseCore incorporate fast, on-chip memory to buffer active working sets and hide off-chip memory latency. However, to optimize total-cost-of-ownership (TCO) and maximize silicon compute density, each SparseCore tile is provisioned with a strictly bounded capacity of fast scratchpad memory: SPMEM.

This capacity constraint becomes a severe bottleneck as batch sample counts and embedding feature widths increase. In production models, a single sample row can contain up to 100,000 raw feature lookup IDs due to cross-features and dense interaction histories. Although on-chip ID deduplication compresses redundant requests down to around 500 unique vectors, staging embedding vectors alongside the large array of lookup IDs still exhausts SPMEM capacity, causing compile-time out-of-memory failures.

\begin{figure}
  \centering
  \includegraphics[width=\columnwidth]{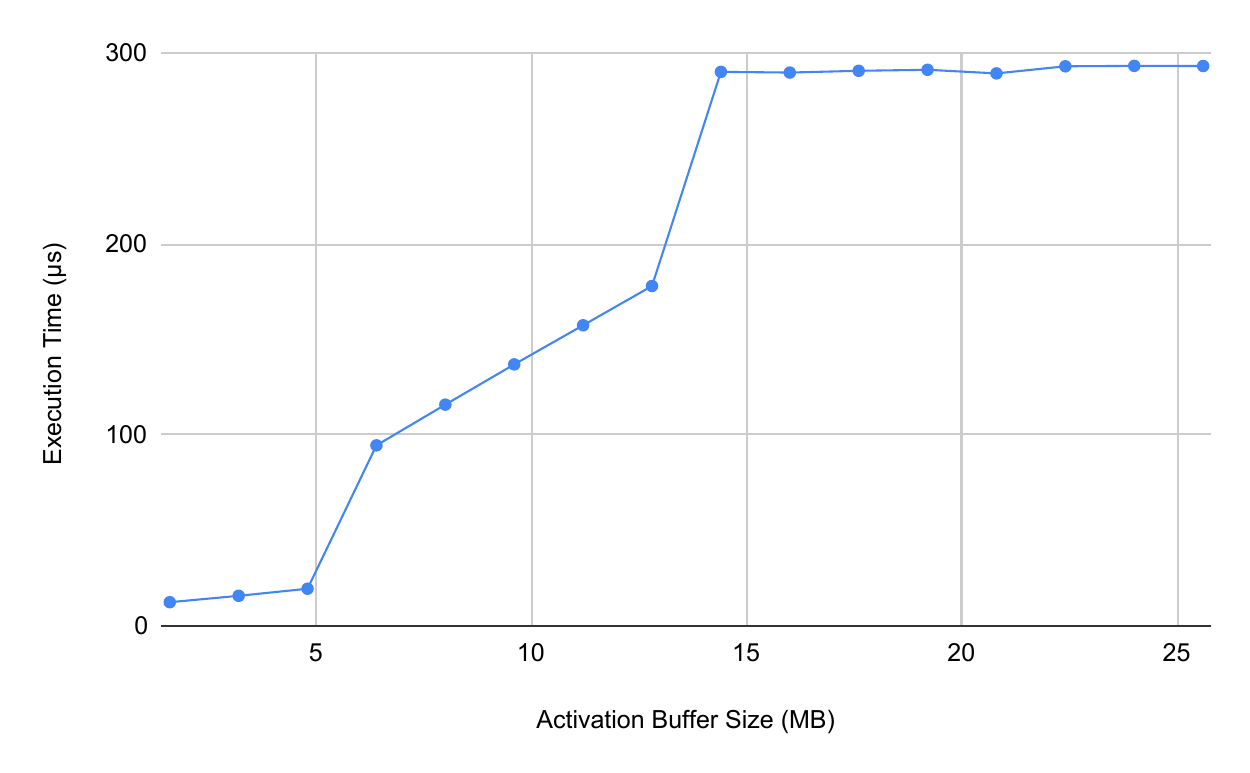}
  \caption{\label{spmem_cliffs} Impact of SPMEM capacity limits on execution latency showing distinct performance cliffs.}
\end{figure}

Figure \ref{spmem_cliffs} shows the latency impact of SPMEM capacity limits as activation size increases, resulting in two distinct performance cliffs. The first occurs at approximately 5\,MB, when activation sizes exceed SPMEM limits and the compiler must split working sets into smaller chunks, requiring multiple passes over input data. The second cliff occurs at approximately 13\,MB, caused by falling back from dynamic window pipelining to a static window technique. To mitigate these cliffs and scale to massive workloads, we implement the following optimizations.

\subsubsection{Static Window Pipelining}
\label{swp_section}
\begin{figure}
  \centering
  \includegraphics[width=\columnwidth]{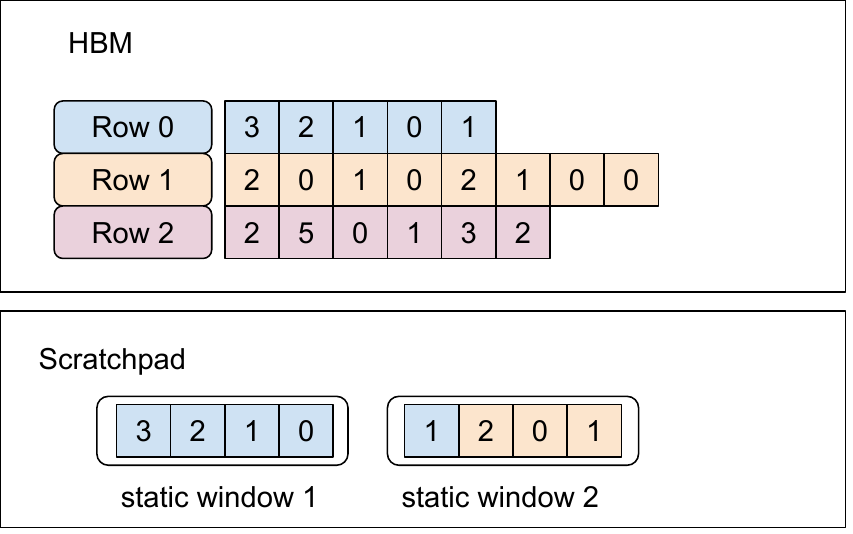}
  \caption{\label{static_windowing_hbm} Static-windowed embedding staging for oversized rows in HBM.}
\end{figure}

\begin{figure}
  \centering
  \includegraphics[width=\columnwidth]{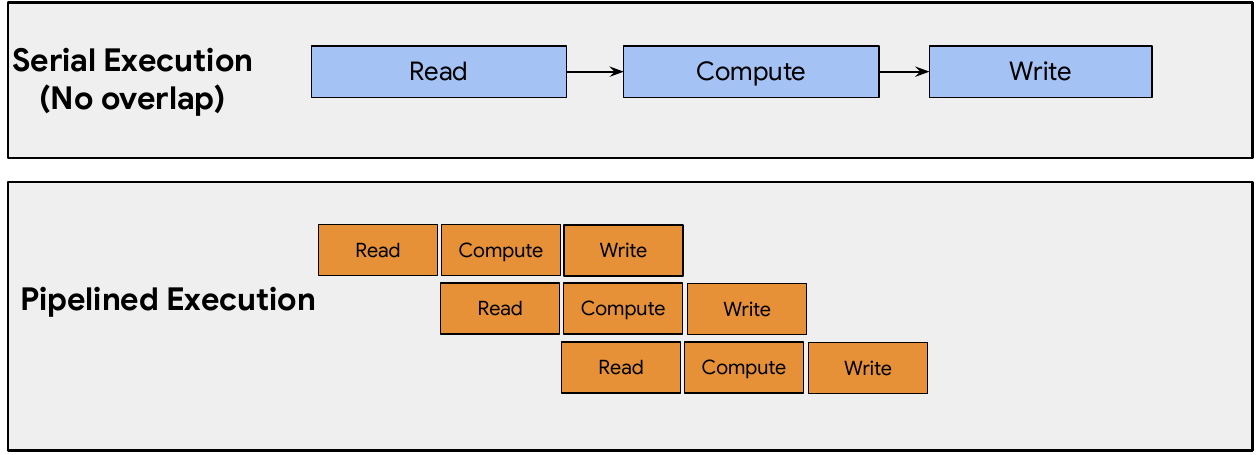}
  \caption{\label{static_window_pipelining} Double-buffered pipeline stages in static-window pipelining.}
\end{figure}

To accommodate massive activation volumes without triggering out-of-memory errors, we adapt software pipelining principles to the SparseCore architecture via \textit{static window pipelining} (SWP). Rather than attempting to stage an entire oversized sample row in memory at once, SWP decomposes massive tensors into uniform, fixed-size windows. This decouples lookup ID volumes and embedding vector counts from physical SPMEM limits, allowing the SparseCore to process arbitrarily large embedding rows. Furthermore, this predictable chunking supports communication-compute pipelining. Because window sizes are known at compile time, the compiler schedules double-buffering by overlapping high-bandwidth memory (HBM) fetches of the next window with read, compute, and write stages of the current window, as illustrated in Figures \ref{static_windowing_hbm} and \ref{static_window_pipelining}.

As illustrated in Figure \ref{static_windowing_hbm}, when an oversized vector payload cannot physically fit within fast SPMEM, gathered embedding vectors are buffered directly in HBM. For example, with a static window size of 4, a row containing five entries is decomposed into an initial 4-vector chunk gathered and reduced in SPMEM, while the remainder is processed in a subsequent window. The SparseCore streams intermediate partial sums into HBM accumulators.

In addition to supporting unbounded row sizes, SWP provides predictable inter-tile load balancing. Because static windowing subdivides workloads into identical, fixed-size units, every compute tile receives a uniform volume of work per step, neutralizing skew and delivering consistent hardware utilization. However, SWP incurs high-latency HBM accesses. For operations whose working sets fit within SPMEM, we introduce \textit{dynamic window pipelining} (DWP) in Section \ref{vwp_section} to bypass HBM overheads.

\subsubsection{Reduction Buffer Splitting}
Reduction buffer splitting is a compiler optimization technique used to handle operations where the memory required to accumulate results exceeds the capacity of the SPMEM. Conceptually, reduction buffer splitting is analogous to classical loop tiling which is traditionally used to restructure dense matrix computations so that active working sets remain resident in hardware caches. Reduction buffer splitting adapts this principle for sparse, irregular, variable-size data structures to be stored and computed on in limited, fixed-size fast scratchpad memory.
\begin{figure}
  \centering
  \includegraphics[width=\columnwidth]{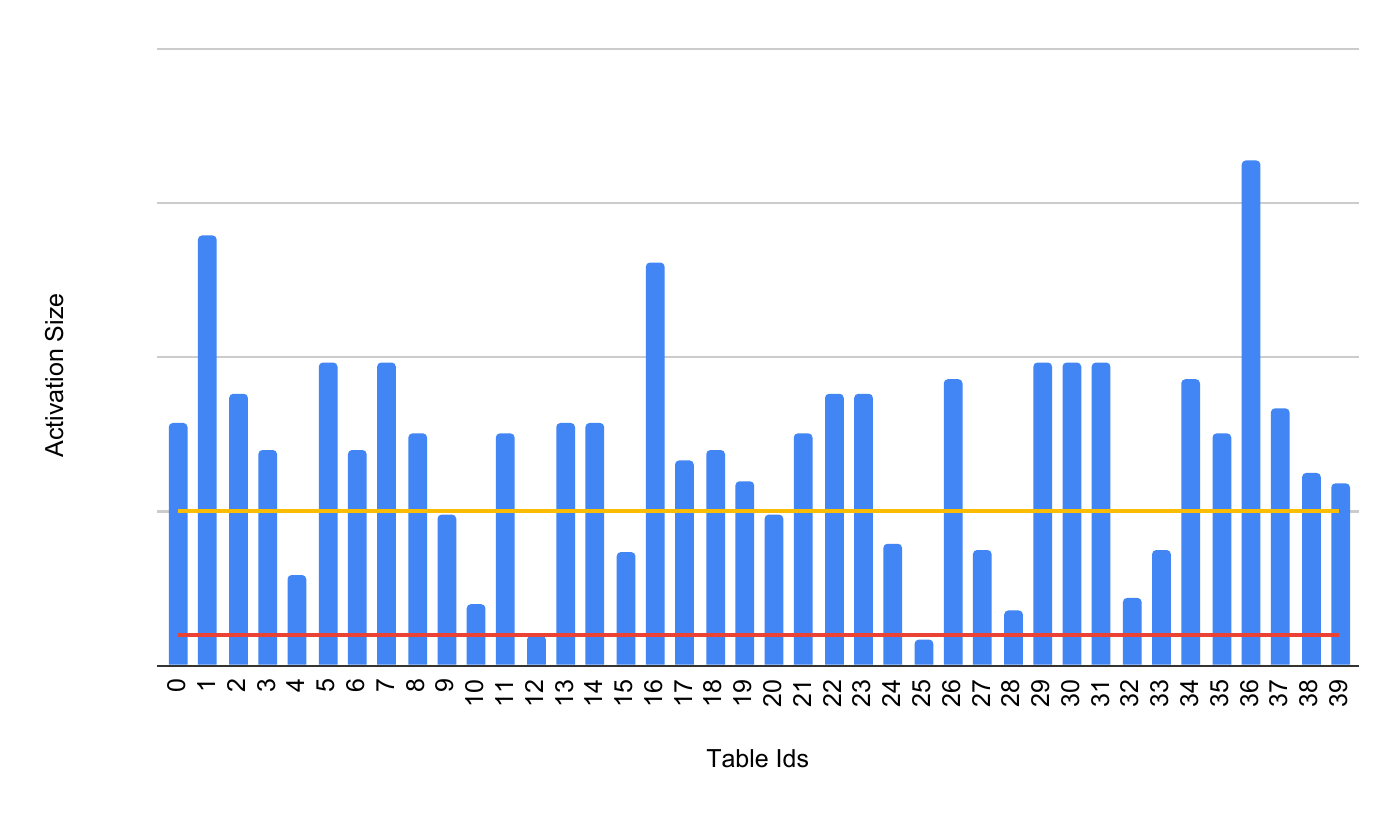}
  \caption{\label{activations_spmem} Activation size distribution relative to SPMEM capacity across production embedding tables.}
\end{figure}

\begin{figure*}
  \centering
  \includegraphics[width=0.8\textwidth]{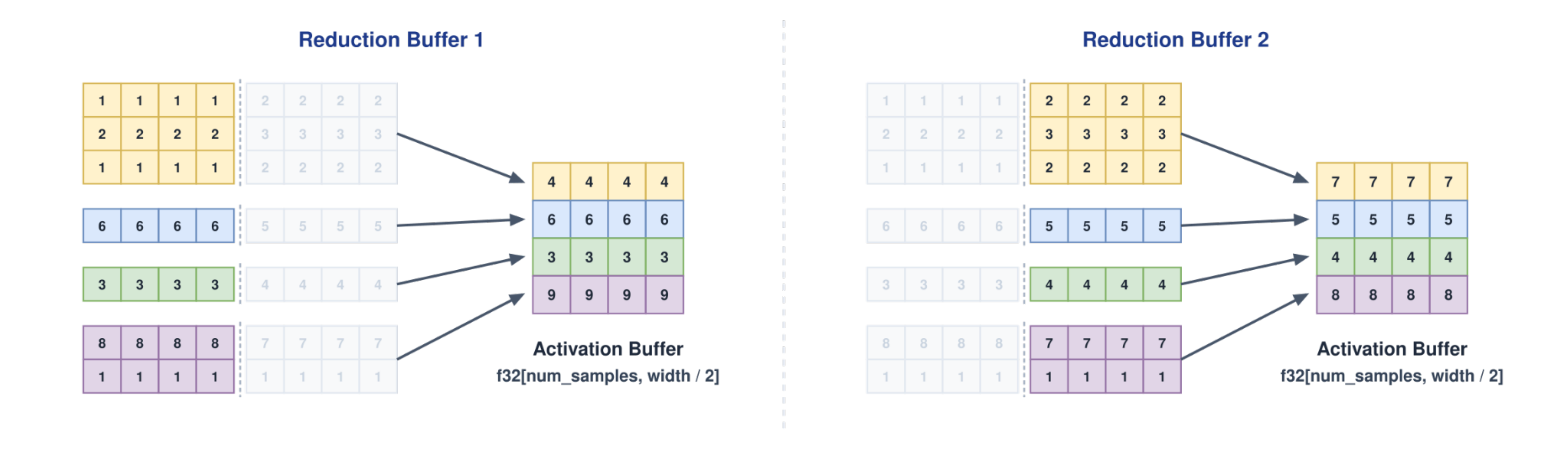}
  \caption{\label{vector_splitting} Architectural example of vector splitting when the split factor is 2.}
\end{figure*}
In LEMs, gather and scatter operations feature primarily during the forward pass when embedding vectors are gathered from a large embedding table based on a set of indices and in the backward pass when accumulated gradient updates are scattered and accumulated back into the appropriate embedding vectors.

When these operands exceed the available SPMEM capacity, performance can degrade significantly. Figure \ref{activations_spmem} shows the distribution of sizes for gather/scatter operands in different tables in an LEM. The yellow line represents the SPMEM size.
As shown, while operands in some tables fit within SPMEM's constraints, the majority of operations require operand sizes that significantly exceed this capacity. In order to address this constraint, we’ve implemented reduction buffer splitting. Rather than evicting the entire working set to slow memory, the compiler partitions the reduction buffer along a target dimension so that each discrete slice fits strictly within SPMEM. Execution then proceeds in sequential passes. During each pass, the accelerator stages a single slice in fast memory, performs hardware-accelerated atomic reductions exclusively for that active region, and writes out the result before loading the next slice.

In each pass, only a slice of the reduction buffer is staged in the fast SPMEM. We iterate through the inputs, performing hardware-atomic reductions strictly for the elements belonging to the active slice. Once the slice is complete, it is written out, and the next slice is loaded into SPMEM. Depending on the underlying tensor geometry, the compiler employs one of two splitting strategies. In vector splitting, buffers are partitioned vertically across the embedding feature width (e.g., processing a $128$-wide vector in two $64$-element passes). An example of vector splitting is shown in Figure \ref{vector_splitting}. By transforming a single large reduction into multiple SPMEM-resident passes, we bypass HBM latency stalls and preserve hardware-level atomic performance.

\subsubsection{Logical Sub-Sharding}
Logical sub-sharding divides the ``logical partition'' (the segment of the embedding table assigned to a specific SparseCore) into smaller, manageable chunks processed within local memory bounds.

This technique provides two primary benefits. First, it mitigates scratchpad memory pressure: large reductions that would otherwise overflow SPMEM are broken into sub-operations that fit entirely within fast SRAM buffers, preserving the benefits of hardware-accelerated atomics. Second, it enables latency hiding: processing data in sub-shard increments allows the compiler to interleave HBM-to-SPMEM data transfers for upcoming sub-chunks with computation of the active sub-chunk. This effectively virtualizes SPMEM capacity, allowing datasets larger than physical SRAM to be processed while minimizing HBM latency exposure.

Logical sub-sharding is deployed alongside dynamic window pipelining (DWP) and reduction buffer splitting. It also synergizes with the dynamic work queue described in Section \ref{dynamic_queue_section}: a higher count of logical sub-shards decreases task granularity, enabling tiles to dynamically balance workloads under low synchronization overhead.

\subsection{Dynamic Sparsity in Compute Kernels}
\label{dynamic_sparsity_section}
Sparse layer performance is heavily dictated by the number of lookups directed to any given shard in a given step. This data-dependent sparsity manifests as significant load imbalances at multiple levels of the distributed system.

\begin{figure}
  \centering
  \includegraphics[width=\columnwidth]{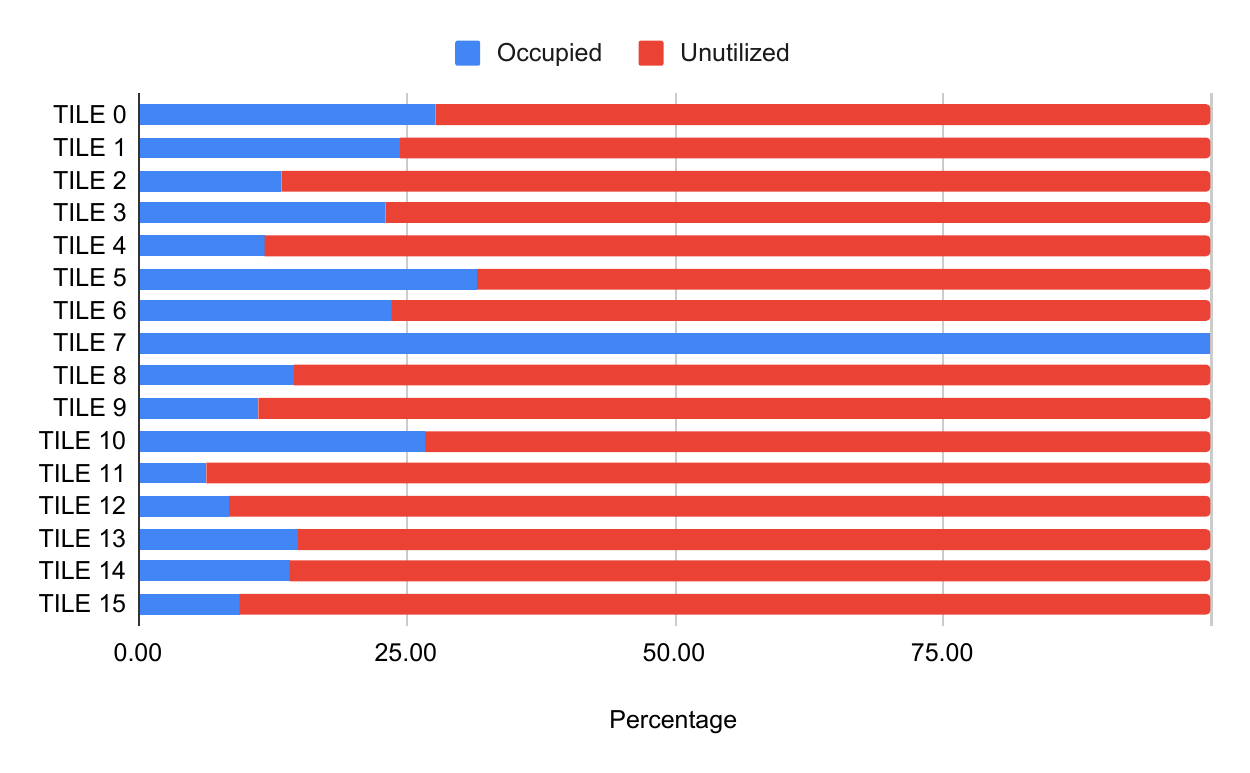}
  \caption{\label{tile_skew} SparseCore tile utilization demonstrating severe load imbalance on sparse production inputs.}
\end{figure}

Figure \ref{tile_skew} shows the activity distribution across SparseCore tiles during training of a Google production model, where the most active tile reaches 100\% utilization while remaining tiles achieve only an average of 17\% utilization. This intra-chip imbalance occurs because different samples require widely varying numbers of embedding vectors. During reduction, gathered vectors are distributed across execution tiles in a SparseCore. Tiles assigned data from low-traffic shards finish early and sit idle, leaving overall kernel throughput bottlenecked by the straggler tile.

\subsubsection{Dynamic Window Pipelining}
\label{vwp_section}
\begin{figure}
  \centering
  \includegraphics[width=\columnwidth]{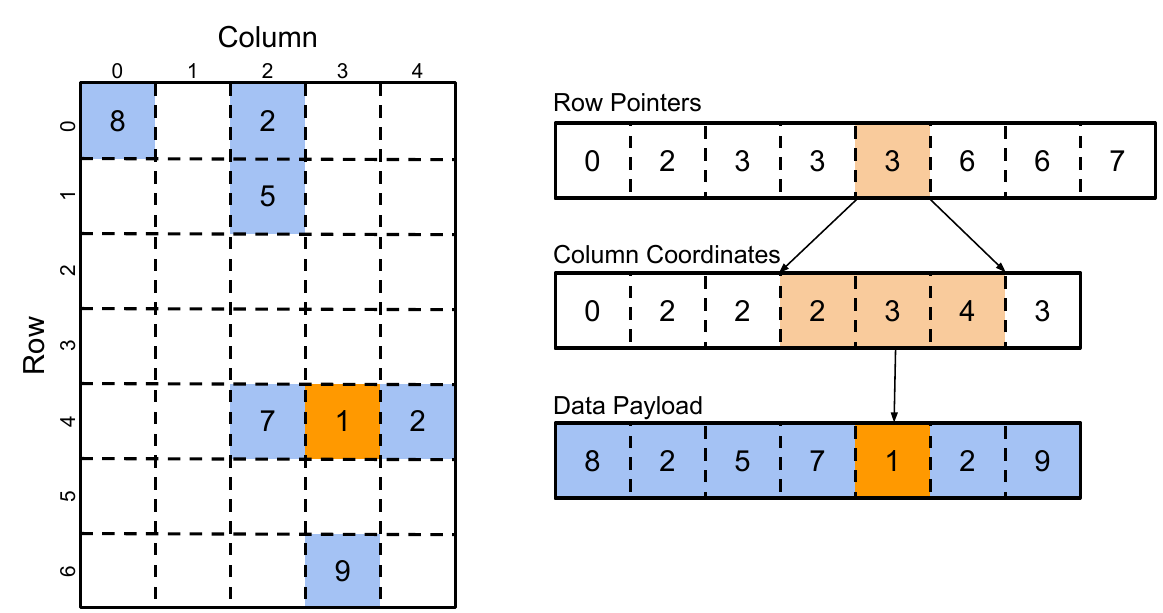}
  \caption{\label{csr_matrix_example} Example of a sparse matrix stored in Compressed Sparse Row (CSR) format.}
\end{figure}

The severe on-chip load imbalances described above are fundamentally driven by variable, data-dependent sizes of sparse inputs. In embedding lookups, data is often represented in sparse formats like compressed sparse row (CSR), in which different rows representing samples may each contain a highly variable number of non-zero elements representing embedding IDs. Figure \ref{csr_matrix_example} illustrates how a matrix is stored in CSR using three one-dimensional arrays (row pointers, column indices, and non-zero values).

Because the accelerator must stage complete rows of gathered embedding vectors to compute a reduction, processing this sparse data structure through a static pipeline severely exacerbates performance bottlenecks. Specifically, input-dependent variable nature in sparse-row sizes in CSR format inputs prevents the SWP technique discussed in Section \ref{swp_section} from achieving optimal performance, as it cannot efficiently stage variable-sized operands within scratchpad memory. It forces the compiler to size buffers for the worst-case scenario and fall back to high-latency, HBM usage.

\begin{figure}
  \centering
  \includegraphics[width=\columnwidth]{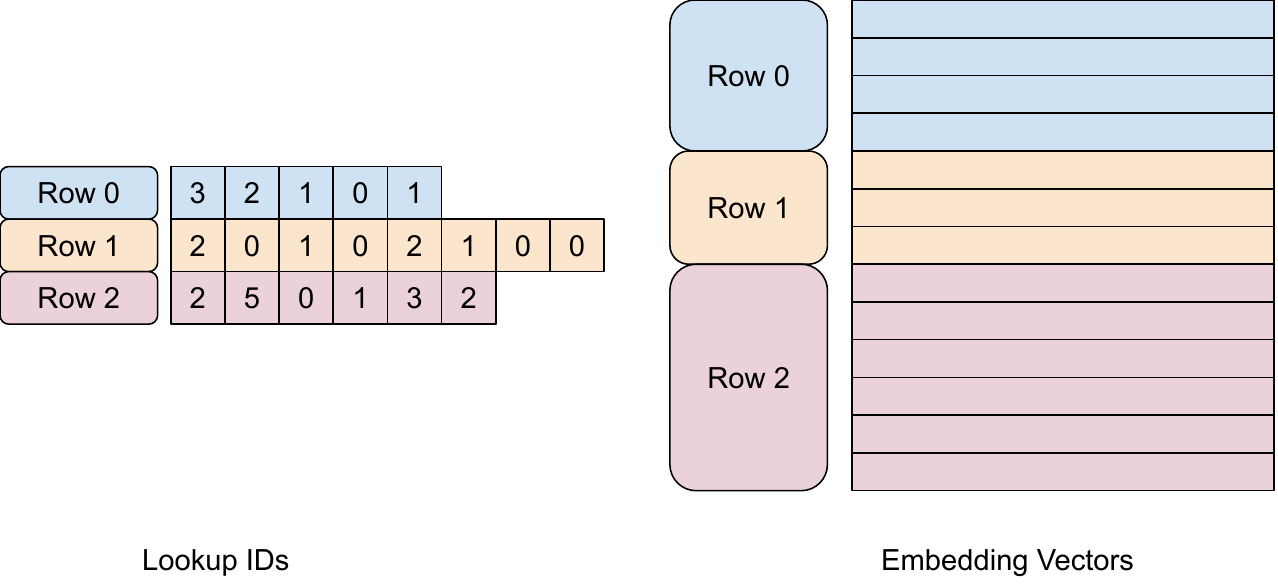}
  \caption{\label{csr_input} Input data representation for embedding lookups in CSR format.}
\end{figure}

Consider Figure \ref{csr_input}, which illustrates the data structure of an embedding lookup operation. Both lookup IDs and gathered embedding vectors are represented in CSR format. To compute sample reductions, static windowing (SWP) would require sizing buffers to accommodate the largest row (Row 2, requiring $6 \times \mathsf{embedding\_width}$). For smaller rows (Rows 0 and 1), this causes extensive memory padding, wasted bandwidth, and scratchpad underutilization. So while SWP reliably processes operands of arbitrarily large sizes, its indiscriminate reliance on high-latency HBM inherently limits peak throughput.

\begin{figure}
  \centering
  \includegraphics[width=\columnwidth]{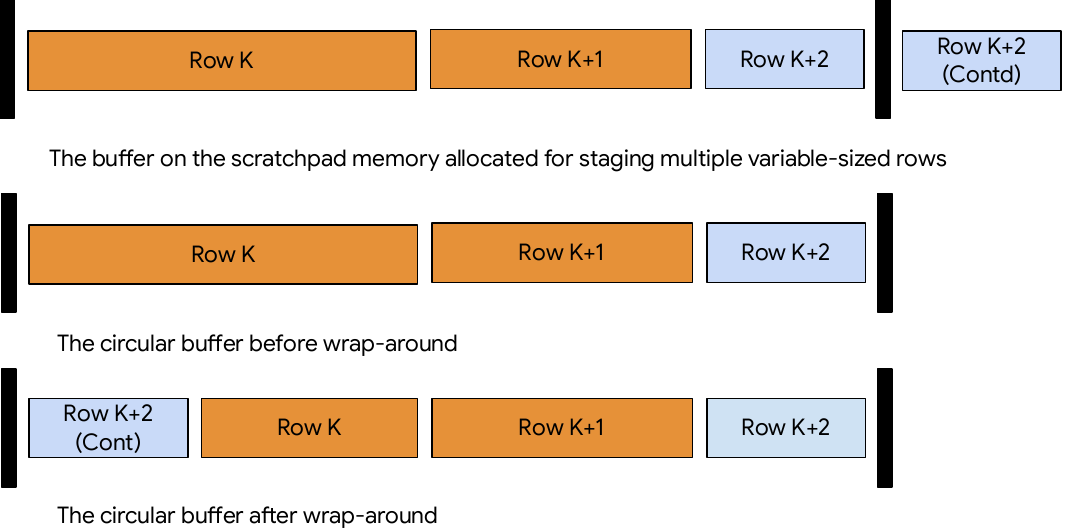}
  \caption{\label{vwp_example} Dynamic-window processing of non-uniform row inputs using circular buffer allocation.}
\end{figure}

\begin{figure}
  \centering
  \includegraphics[width=\columnwidth]{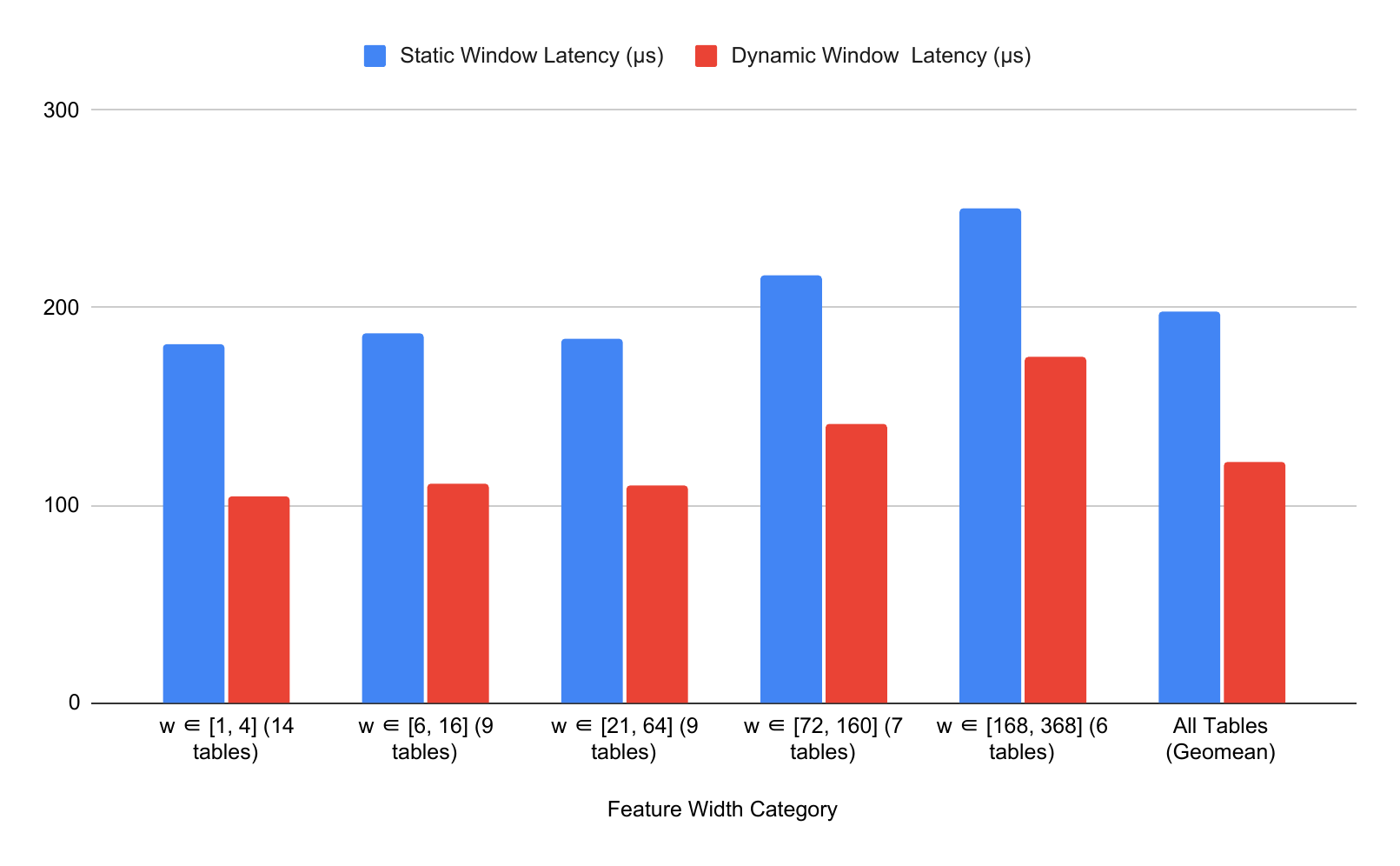}
  \caption{\label{dynamic_vs_static} Performance improvement of dynamic-window vs.\ static-window pipelining across feature-width tiers.}
\end{figure}

To resolve this inefficiency, we implement \textit{dynamic window pipelining} (DWP), which brings hardware-level double buffering to irregular data structures. DWP dynamically adjusts window allocations to match the exact memory requirements of each sparse row, eliminating padding. As shown in Figure \ref{vwp_example}, backing storage is managed as a circular queue. This sliding buffer abstraction allows the pipeline to continuously advance through SPMEM, immediately reclaiming memory from completed rows and streaming in subsequent variable-length rows without stalling.

To select the optimal pipelining strategy, the compiler utilizes feedback-directed optimization (FDO). A runtime profiling module analyzes live input CSR streams during training and extracts static row-size bounds. The compiler uses this information to determine the optimal path for each table: tables with working sets that fit within SPMEM limits are compiled for the dynamic window path, while tables with oversized rows are routed to the static window path.

We benchmarked DWP against an SWP baseline across 45 production embedding tables with feature widths ranging from 1 to 368. As shown in Figure \ref{dynamic_vs_static}, we categorize the tables into five feature-width tiers alongside the overall geometric mean. DWP consistently outperforms static-window double-buffering across all categories, delivering a $1.64\mathsf{x}$ overall geometric mean speedup (reducing latency by $38.8\%$ on average). The performance gains are highest in narrow feature tables (achieving a $1.74\mathsf{x}$ average speedup for feature widths 1 to 4), where static-window padding otherwise wastes substantial memory bandwidth, and remain significant even for large feature widths ($1.43\mathsf{x}$ average speedup for widths up to $368$).

\subsubsection{LEM-Aware Loop Optimizations}
Sparse computations must contend with irregular data access, dynamic lookup volumes, and severe load imbalances. These challenges frequently manifest as access hotspots, SIMD underutilization, and memory pipeline stalls. Furthermore, this dynamic behavior prevents the use of aggressive static optimizations like fixed-stride vectorization and software pipelining. A key difficulty lies in vectorizing sparse loops. While the inner dimension (embedding feature width) is known statically, the outer dimension (unique embedding requests per shard) is strictly data-dependent and only resolvable at runtime. To guarantee high performance decoupled from data-dependent fluctuations, we employ several key LEM-aware loop optimization techniques.

\textit{Adaptive SIMD dimension vectorization.} The compiler analyzes the embedding table dimensions and expected lookup patterns to select the optimal vectorization dimension. For standard pipelines, this analysis typically results in the outer loop being mapped directly to the hardware SIMD lanes.

\textit{Memory-utilization-guided loop unrolling.} To hide long DMA and indirect stream latencies, the compiler calculates optimal unroll factors to maximize HBM burst bandwidth without overflowing SPMEM capacity. To prevent this aggressive unrolling from causing register spilling, the Machine IR (MIR) loop unroller is directly guided by live variable analysis and register pressure cost models.

\subsubsection{Dynamic Work Queue for Tile-Level Load Balancing}
\label{dynamic_queue_section}
While Dynamic Window Pipelining (Section \ref{vwp_section}) efficiently overlaps memory accesses with computation, distributing these work items across compute tiles introduces a secondary bottleneck. If rows are assigned to tiles using a rigid partition where each tile receives an equal number of consecutive rows, the heavy-tailed nature of embedding distributions creates intra-chip load imbalances. Figure \ref{tile_skew} illustrates this severe intra-chip imbalance. While a few heavily burdened tiles dictate the critical path, the majority of the compute units finish early and stall at the final synchronization barrier, drastically degrading overall chip utilization.
\begin{figure} \includegraphics[width=\linewidth]{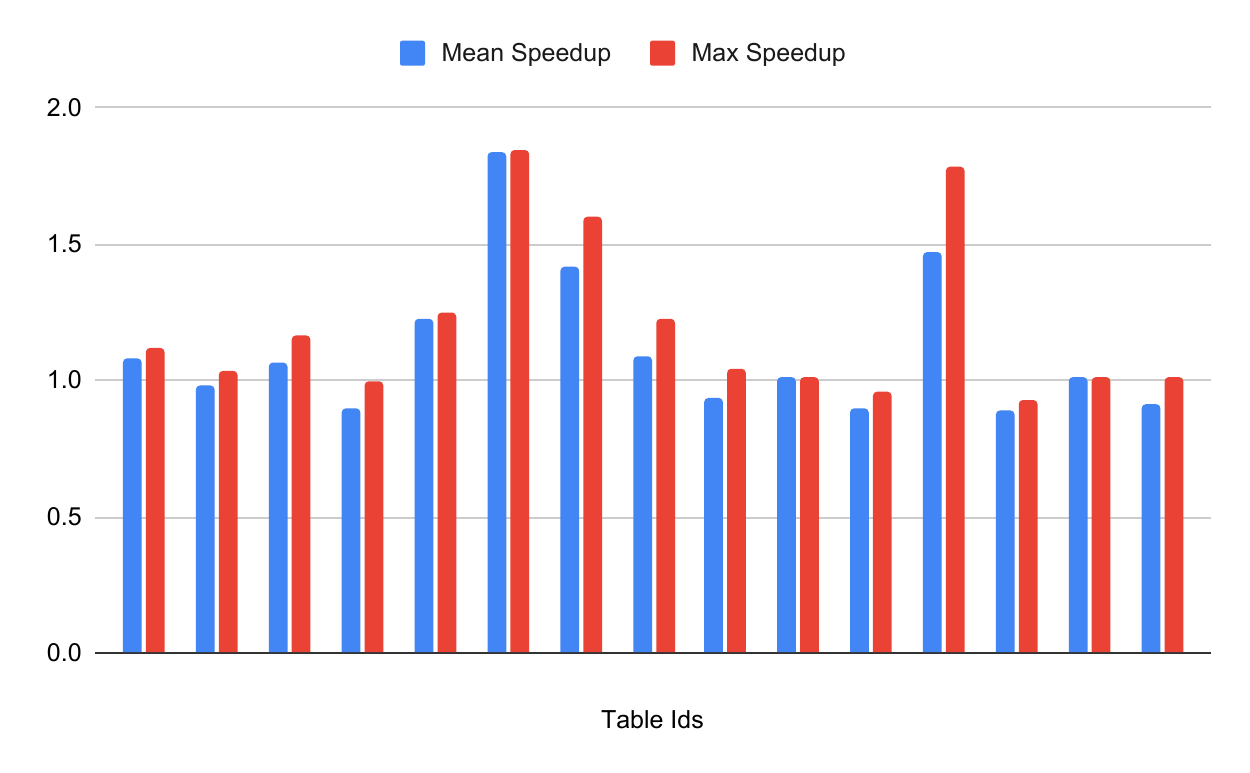} \caption{\label{load_balance_tile_speedup} Speedup due to dynamic-work-queue-managed load balancing.} \end{figure}
To address this concern, we replaced the static schedule with a DWP work queue. Instead of receiving fixed row assignments, tiles atomically retrieve pending work items from a shared queue, and execute them independently. Figure \ref{load_balance_tile_speedup} illustrates the average and maximum table-level speedups achieved by replacing the static schedule with a DWP work queue. As shown, highly skewed tables see a massive benefit, achieving up to a 1.8$\times$ throughput. Crucially, the dynamic work queue introduces negligible synchronization overhead. As shown, even in the worst-case scenario, performance remains at parity with the static baseline (1.0 speedup), ensuring no degradation.

\section{Related Work}
To keep pace with the computational demands of industrial-scale machine learning models, domain-specific architectures such as the Google Tensor Processing Unit (TPU) have delivered substantial performance gains in production environments \cite{jouppi2017,tpuv2v32021}.

However, sparsity remains a defining characteristic of LEMs. While traditional hardware accelerators excel at dense matrix operations in transformers and convolutional networks, they face severe memory bandwidth and communication bottlenecks on irregular, data-dependent LEM operations. Modern TPU architectures starting with TPU v4 incorporate specialized hardware support in the form of the SparseCore to accelerate sparse lookups and irregular data movement \cite{tpuv42023}. Recent efforts by Chen et al.\ \cite{chen2025} and Joo et al.\ \cite{coruscant2025} have explored accelerating sparse workloads on NVIDIA GPU Sparse Tensor Cores. However, these cores require rigid, structured sparsity patterns which is fundamentally different from the unstructured sparsity inherent to LEMs.

Several academic architectures have investigated unstructured sparse matrix operations in simulation (e.g., ExTensor \cite{extensor2019}, spArch \cite{sparch2020}, SPADE \cite{spade2023}, Flexagon \cite{flexagon2023}, and ACES \cite{aces2024}). However, these designs predominantly focus on isolated, single-node execution, leaving unaddressed the distributed complexities, heavy interconnect traffic, and cluster-wide hotspotting characteristic of hyperscale deployments.

In compilers, sparse tensor representations and algebra compilers have been extensively explored \cite{bikpandav2026,cstf,dtcspmm,taco2017,atl2026,bik2022}. While these compilers optimize local tensor operations, scaling recommendation models requires partitioning massive tables across distributed memory networks \cite{mudigere2022}. Algorithmic optimizations such as RecShard \cite{recshard} and RECom \cite{recom} employ feature-balancing and kernel fusion to optimize GPU memory bandwidth.

In industry, Mudigere et al.\ detailed the co-design of Meta's ZionEX platform and Neo software stack for 12-trillion-parameter recommendation models \cite{mudigere2022}. Additional work on Meta's MTIA accelerators highlighted compiler mapping for specialized memory hierarchies \cite{mtia,mtia2}. Within the AWS ecosystem, evaluations of Trainium and Inferentia emphasize compiler-managed memory hierarchies to prevent HBM spilling \cite{neuronmm,trainium}. Complementing these efforts, our work provides an empirical characterization of emergent bottlenecks in production LEM workloads on the TPU SparseCore, demonstrating how architecture-aware compiler optimizations unlock substantial real-world speedups.

\section{Conclusion}
Sustainable scaling of Large Embedding Models is fundamentally constrained by physical bandwidth and capacity limits of accelerator memory and inter-chip networks. As our deployment on the Google TPU SparseCore demonstrates, dynamic and irregular sparse workloads introduce severe communication overheads and multi-level load imbalances. The core contribution of our work lies in not just implementing specialized mechanisms for the Google TPU SparseCore such as dynamic-window pipelining, reduction buffer splitting, ID deduplication, and dynamic work queues, but also in conducting a fleet-wide characterization of their impact. By applying this suite of hardware-aware optimizations, we deliver a 2.3x speedup in step time. Ultimately, our work provides an exploration into the emergent bottlenecks of massive-scale, production sparse workloads, and empirically demonstrates the effectiveness of tailored, hardware-aware compiler optimizations in successfully unlocking substantial performance gains on domain-specific accelerators.

\bibliographystyle{mlsys2025}
\bibliography{sparsecore}

\end{document}